%% file: main.tex
\documentclass[journal]{IEEEtran}

\usepackage{amsmath,amssymb,mathtools}
\usepackage{array}
\usepackage{booktabs}
\usepackage{cite}
\usepackage{graphicx}
\usepackage{siunitx}
\usepackage{url}
\usepackage{microtype}
\usepackage{xcolor}
\colorlet{Ink}{black}
\colorlet{Accent}{black}
\usepackage[colorlinks=true,linkcolor=Ink,citecolor=Accent,urlcolor=Accent,bookmarksnumbered]{hyperref}
\makeatletter
\renewcommand{\section}{\@startsection{section}{1}{\z@}%
  {2.6ex plus .8ex minus .5ex}{1ex plus .2ex}%
  {\normalfont\large\bfseries\color{Ink}\raggedright}}
\renewcommand{\subsection}{\@startsection{subsection}{2}{\z@}%
  {2ex plus .6ex minus .3ex}{.75ex plus .2ex}%
  {\normalfont\normalsize\bfseries\color{Ink}\raggedright}}
\makeatother
\newcommand{\paperheading}{\sffamily\footnotesize\color{Ink}%
  Electric aircraft charging\enspace\textbar\enspace PLL synchronization}
\hypersetup{pdfauthor={Ziqi Zhang},pdftitle={Distributed Clearing of Electric Aircraft Charging Under PLL Synchronization Constraints}}
\newcommand{\He}{\operatorname{He}}
\newcommand{\diag}{\operatorname{diag}}

\newtheorem{proposition}{Proposition}
\newtheorem{theorem}{Theorem}

\title{\color{Ink}\bfseries\fontsize{22}{25}\selectfont
Distributed Clearing of Electric Aircraft Charging\\
Under PLL Synchronization Constraints}
\author{\normalsize\bfseries Ziqi Zhang\\[3pt]\normalfont
\small College of Automation Engineering, Nanjing University of Aeronautics and Astronautics\\
\small Nanjing 211100, China\\
\small\href{mailto:1124562662@qq.com}{1124562662@qq.com}}

\IEEEaftertitletext{%
\vspace{-10pt}
\noindent\begin{minipage}{\textwidth}
{\color{Accent}\hrule height 0.8pt}
\vspace{7pt}
\small\linespread{1.08}\selectfont
\textbf{\color{Ink}Abstract}\enspace
Flight schedules determine where electric aircraft can charge and which
chargers can supply reactive power. On a weak feeder, these decisions
also affect the ability of grid-following converters to synchronize.
We formulate joint fleet and feeder scheduling as a second-order cone
program with a sufficient stability condition for a reduced model of
phase-locked loops (PLLs) with common proportional and integral gains.
The condition bounds each pairwise interaction over a continuous interval
of voltage angle differences. A scaled diagonally dominant decomposition
then couples these bounds to the squared voltages and power flows used
in dispatch. A two-block alternating direction method of multipliers
separates the fleet and network decisions. On a public 33-bus feeder with
four synthetic airports, imposing the synchronization condition raises
system cost by 0.22\%. At the selected stiffness requirement, disabling
reactive support makes the constrained problem infeasible even with
vehicle-to-grid discharge available. The distributed method meets both
stopping tolerances in 71 iterations. Independent AC power-flow recovery
confirms steady-state feasibility for the reported feasible policies.
The stability guarantee applies at the scheduled voltage magnitudes and
uniformly over the prescribed angle intervals of the reduced model.
\par\smallskip
\textbf{\color{Ink}Keywords}\enspace
Electric aircraft, phase-locked loops, small-signal stability, market clearing, second-order cone programming.
\vspace{7pt}
{\color{Accent}\hrule height 0.45pt}
\end{minipage}\par\vspace{12pt}}

\begin{document}
\maketitle
\thispagestyle{empty}
\raggedbottom

\input{sections/introduction}
\input{sections/preliminaries}

\input{sections/main_method}

\input{sections/case_studies}
\input{sections/conclusion}

\bibliographystyle{IEEEtran}
\begingroup
\IEEEtriggeratref{21}

\bibliography{references}
\endgroup

\end{document}

%% file: sections/introduction.tex
\section{Introduction}
\label{sec:introduction}

\subsection{Flight Schedules and Grid Flexibility}

A departing aircraft takes both its battery and its ability to exchange
power with the feeder to another airport. A schedule that assigns
charging to the least expensive period can therefore concentrate
converter demand at a weak bus while leaving little reactive capacity
there. For grid-following (GFL) chargers, the operating point affects
synchronization through the phase-locked loop (PLL). This raises a
scheduling question. Which combinations of flights, charging,
vehicle-to-grid (V2G) discharge, and reactive support can a fleet offer
while meeting a specified synchronization requirement?

We study a fleet of identical aircraft on a radial distribution feeder.
The fleet operator allocates aircraft and stored energy across airport
locations and time. The network operator evaluates a sufficient condition
for a reduced proportional--integral PLL (PI-PLL) model at the resulting
power injections and voltage magnitudes. The two operators coordinate
through active and reactive power at each airport.

\input{sections/related_work}

\subsection{Contributions}

We study how the location and timing of flights affect the cost of a
specified synchronization requirement. Two aspects of the problem
complicate scheduling. Aircraft movements determine which converter
injections are available, and the radial feeder model schedules squared
voltage magnitudes without explicitly scheduling bus angles.

\begin{enumerate}
\item We derive a sufficient stability condition for homogeneous
PI-PLLs. We evaluate the largest magnitude of each pairwise interaction
over a continuous angle interval. An affine lower bound on the diagonal
and an SDD decomposition yield a second-order cone program (SOCP) for
fixed scaling and voltage references.
\item We embed the condition in a clearing model that minimizes the
combined cost of flight operations, power purchases, battery use,
and reactive support. A time-expanded network ties each airport's
power capability to its ground fleet.
\item We separate fleet and feeder decisions using the alternating
direction method of multipliers (ADMM). The consensus multipliers
price active and reactive exchanges in the continuous model.
A four-airport study compares centralized and distributed schedules
and checks recovered AC voltages and angles.
\end{enumerate}

%% file: sections/related_work.tex
\subsection{Related Work}
\label{sec:related_work}

Electric-aircraft studies have coordinated fleet dispatch with charging and
grid services \cite{shihab2020evtolDispatch,guo2022aviationToGrid}, assessed
airport-grid impacts \cite{paudyal2024evtolGridImpact,solanki2023vertiport}, and
coupled urban-air mobility with smart charging or power-network planning
\cite{wu2025uamSmartCharging,yao2026aamPlanning}.  Recent formulations further
combine electric vertical takeoff and landing (eVTOL) schedules with AC optimal power flow or airport-specific prices
\cite{yuan2026evtolPowerSystems,dong2026flightAware}.  Airport frequency
control through V2G and aviation-to-grid flexibility has also been studied
\cite{liu2025airportV2GA2G}. Li et al.~\cite{li2026aircraftBss}
coordinate charging at airport battery swapping stations subject to
grid voltage and overload limits. These formulations coordinate aircraft energy
demand with power-system operation through energy balance, capacity and
power-flow limits, prices, uncertainty, and frequency services.  Table~\ref{tab:literature-comparison} compares the operational models.
Our focus is the dependence of multi-infeed PLL synchronization on
the injections available under a feasible flight schedule.

Small-signal-stability-constrained optimal power flow (SSS-OPF) has developed
from critical-mode sensitivities and sequential optimization
\cite{gan2000sssopf,chung2004rescheduling,condren2006expectedSecurity,
li2019sequentialSSS} to Lyapunov, convex, and inverter-oriented formulations
\cite{pareek2021convexSSSOPF,pullaguram2022inverterSSSOPF,
yang2023robustDFIGSSSOPF,chu2025droStability}.  The closest operational work
derives GFL equilibrium-existence and synchronization constraints, converts
stability limits to linear or second-order cone forms, and embeds them in
scheduling models \cite{chu2023stabilityPartI,chu2023stabilityPartII,
chu2026unifiedMultistability,xu2025sequentialStability}.  Graph-based local
certificates and decentralized SSS-OPF with nodal stability shadow prices have
also been developed \cite{bacic2026graphStability,
wang2026decentralizedSSSOPF}.  These works establish tractable stability
constraints and their economic interpretation for resources associated with
fixed buses.  In the present setting, aircraft movements make the feasible
airport injections time- and location-dependent.  Here a scaled diagonally dominant (SDD) constraint incorporates the worst interaction over each prescribed angle interval.

V2G studies link mobile batteries to distribution prices, coupled
transportation networks, and reactive support
\cite{kempton2005v2gfundamentals,li2014evDLMP,wei2018networkEquilibrium,
wang2019reactiveEV}. Converter studies address small-signal stability
and control in weak charging networks
\cite{du2020dcEVstability,fu2020dcEVplanning,wang2024weakGridEV}.
Prior pricing models value short-circuit current, multiple stability
services, and nodal small-signal support
\cite{chu2024sccPricing,jiang2026stabilityMarket,wang2026decentralizedSSSOPF}.
Here the priced quantities are the total active and reactive exchanges
between the fleet and feeder.

\begin{table*}[t]
\caption{Comparison With Closely Related Operational Formulations}
\label{tab:literature-comparison}
\centering
\footnotesize
\setlength{\tabcolsep}{4pt}
\begin{tabular}{@{}
>{\raggedright\arraybackslash}p{0.165\textwidth}
>{\raggedright\arraybackslash}p{0.18\textwidth}
>{\raggedright\arraybackslash}p{0.17\textwidth}
>{\raggedright\arraybackslash}p{0.235\textwidth}
>{\raggedright\arraybackslash}p{0.18\textwidth}@{}}
\toprule
\textbf{Study} & \textbf{Mobility} & \textbf{Grid operation} &
\textbf{Synchronization} & \textbf{Coordination} \\
\midrule
Dong et al.\ \cite{dong2026flightAware} & Flight-dependent windows &
Prices and capacity limits & --- & Single scheduling model \\
Yuan et al.\ \cite{yuan2026evtolPowerSystems} & eVTOL scheduling & AC-OPF &
--- & Two-stage information exchange \\
Li et al.~\cite{li2026aircraftBss} & Flight-derived energy demand &
Voltage and loading limits & --- & Multi-airport battery swapping \\
Chu and Teng~\cite{chu2023stabilityPartI,chu2023stabilityPartII} & --- &
Inverter scheduling & GFL synchronization, voltage, and frequency constraints &
Centralized optimization \\
Wang and Geng \cite{wang2026decentralizedSSSOPF} & --- &
Inverter-based OPF & Decentralized small-signal criteria & Grid-side
decomposition and shadow prices \\
\textbf{This paper} & Time-expanded flight-feasible fleet & Radial branch-flow model & PI-PLL certificate over continuous angle intervals &
Two-block fleet--grid ADMM \\
\bottomrule
\end{tabular}
\end{table*}

%% file: sections/preliminaries.tex
\section{Preliminaries and Problem Setting}
\label{sec:preliminaries}

\subsection{Coupled Flight--Grid Architecture}

Let $\mathcal A$ denote the airports, $\mathcal T_0$ the ordered time nodes,
and $\mathcal T=\mathcal T_0\setminus\{T\}$ the ground intervals of duration
$\Delta_t$.  The time-expanded flight network contains ground arcs
$(a,t)$ and feasible flight arcs $f\in\mathcal F$.  Each airport $a$ is mapped
to a bus of a radial feeder $\mathcal G=(\mathcal N,\mathcal E)$ rooted at bus
$0$.  Aircraft exchange power only while occupying ground arcs; their
movements therefore change the airport-level charging, V2G, and reactive-power
capability over time.

Let $p^A_{at}>0$ denote net active consumption in MW and $q^A_{at}>0$
reactive injection in MVAr. Network copies $(p^G_{at},q^G_{at})$ use
the same signs and units. The reduced PLL model uses per-unit
\emph{consumption} for both quantities. At the port $i$ of airport $a$,
with system base $S_{\rm b}$ in MVA, we therefore set
\begin{equation}
p_i=p^G_{at}/S_{\rm b},\quad q_i=-q^G_{at}/S_{\rm b},\quad
V_i=\sqrt{v_{i t}} .
\end{equation}
Here the bus voltage is indexed by its associated port. We impose the
synchronization condition in each ground interval.

\begin{figure*}[t]
\centering
\includegraphics[width=\textwidth]{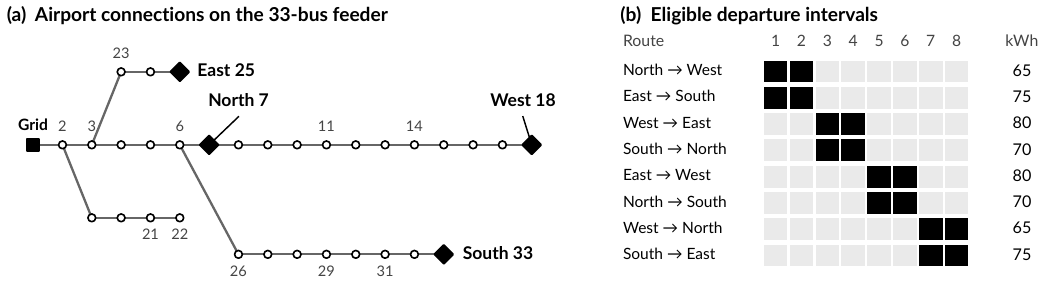}
\caption{Electrical connections and flight options. Bus labels use
one-based numbering. Each of the eight missions requires two aircraft.
Shaded cells mark eligible departures. The last column gives energy per aircraft for a single half-hour flight.}
\label{fig:airport-network}
\end{figure*}

Figure~\ref{fig:airport-network} illustrates these two networks for
the study in Section~\ref{sec:case_studies}. An aircraft can serve
either departure option for its mission, but it cannot provide grid
services while in flight.

\input{sections/system_model}
\input{sections/pll_model}

%% file: sections/system_model.tex
\subsection{Time-Expanded Fleet and Charger Model}
\label{sec:fleet_model}

A feasible flight arc $f\in\mathcal F$ connects an origin--departure node to
a destination--arrival node and consumes
$\varepsilon_f$ MWh per aircraft.  The variables $n^g_{at}$ and $n^f_f$
denote aircraft flow on ground and flight arcs.  Their associated aggregate
departure energies are $e^g_{at}$ and $e^f_f$.  Grid-side charging and V2G
energies are $c_{at}$ and $d_{at}$, respectively.  Hence the energies arriving
at the heads of the two arc types are
\begin{align}
 \widetilde e^g_{at}&=e^g_{at}+\eta_c c_{at}-d_{at}/\eta_d,\label{eq:ground-energy}\\
 \widetilde e^f_f&=e^f_f-\varepsilon_f n^f_f.\label{eq:flight-energy}
\end{align}
At each airport--time node, let $\delta^-$ and $\delta^+$ denote its
incoming and outgoing arcs. Aircraft counts and energy satisfy
\begin{equation}
 \sum_{h\in\delta^-(a,t)}n_h=\sum_{h\in\delta^+(a,t)}n_h,
 \qquad
 \sum_{h\in\delta^-(a,t)}\widetilde e_h
 =\sum_{h\in\delta^+(a,t)}e_h,                         \label{eq:fleet-balance}
\end{equation}
where fixed initial flows enter the entry layer and terminal variables leave
the last layer.  For mission $m$, an assignment $s_{mf}$ is allowed only on
the specified eligible set $\mathcal F_m$ and satisfies
\begin{equation}
 \sum_{f\in\mathcal F_m}s_{mf}=N_m,\qquad
 \sum_{m:f\in\mathcal F_m}s_{mf}\le n^f_f.              \label{eq:task-service}
\end{equation}
Here $N_m$ is the number required for mission $m$. Flight and ground
flows satisfy $0\le n^f_f\le\bar n^f_f$ and $0\le n^g_{at}\le\bar n^g_{at}$,
where the upper bounds specify flight and parking capacity. Assignments
are nonnegative. Unassigned flight flow represents repositioning. All
counts are continuous.

Let $E^{\rm bat}$ be aircraft battery capacity and
$\underline\sigma,\overline\sigma$ the state-of-charge limits.  The
perspective bounds
\begin{equation}
 \underline\sigma E^{\rm bat}n_h\le e_h,\widetilde e_h
 \le\overline\sigma E^{\rm bat}n_h                         \label{eq:arc-soc}
\end{equation}
are imposed on every occupied ground or flight arc, together with a terminal
reserve and, when prescribed, a terminal airport distribution.  Define the
net airport demand as $p^A_{at}=(c_{at}-d_{at})/\Delta_t$, with
$q^A_{at}>0$ denoting reactive injection.  These services are available only
to aircraft on the ground. With $c_{at},d_{at}\ge0$, the interface obeys
\begin{subequations}\label{eq:charger-capability}
\begin{align}
0\le c_{at}&\le\Delta_t\overline P^c_{at}n^g_{at},\\
0\le d_{at}&\le\Delta_t\overline P^d_{at}n^g_{at},\\
|q^A_{at}|&\le\overline Q_{at}n^g_{at},\\
c_{at}+d_{at}&\le\Delta_t\overline S_{at},\\
\left\|(p^A_{at},q^A_{at})\right\|_2&\le \overline S_{at}.
\end{align}
\end{subequations}
The linear energy-throughput limit remains conservative if charge and
discharge coexist, and the second-order cone represents the station
active--reactive capability circle.  The positive throughput cost penalizes
simultaneous cycling.  Continuous cohort flows support the convex-dual price
interpretation in Subsection~\ref{sec:consensus_prices}; restoring integer
counts requires a different pricing model.  Cohorts may pool energy when they
meet, so individual-aircraft battery histories require a separate
disaggregation check.

\subsection{Radial Branch-Flow Model}
\label{sec:network_model}

Every branch $(i,j)\in\mathcal E$ is oriented away from the root.  The variables
$P_{ijt},Q_{ijt},\ell_{ijt}$ are sending-end branch power and squared current,
and $v_{it}=|V_{it}|^2$.  For airports $\mathcal A_j$ at bus $j$, write
$\bar p^G_{jt}=\sum_{a\in\mathcal A_j}p^G_{at}/S_{\rm b}$ and
$\bar q^G_{jt}=\sum_{a\in\mathcal A_j}q^G_{at}/S_{\rm b}$.
With per-unit background demands $(p^d_{jt},q^d_{jt})$ and series
impedances $r_{ij}+\mathrm{j}x_{ij}$, the branch equations are

\begin{subequations}\label{eq:distflow}
\begin{align}
P_{ijt}&=p^d_{jt}+\bar p^G_{jt}+\sum_{k:(j,k)\in\mathcal E}P_{jkt}
          +r_{ij}\ell_{ijt},\label{eq:distflow-p}\\
Q_{ijt}&=q^d_{jt}-\bar q^G_{jt}+\sum_{k:(j,k)\in\mathcal E}Q_{jkt}
          +x_{ij}\ell_{ijt},\label{eq:distflow-q}\\
v_{jt}&=v_{it}-2(r_{ij}P_{ijt}+x_{ij}Q_{ijt})
 +(r_{ij}^2+x_{ij}^2)\ell_{ijt},\label{eq:distflow-v}\\
P_{ijt}^2+Q_{ijt}^2&\le v_{it}\ell_{ijt}.\label{eq:distflow-soc}
\end{align}
\end{subequations}
The root balance is defined analogously without an incoming branch.  Voltage,
current, and root import/export limits complete the network set
$\mathcal Y_{\rm net}$.  Equation~\eqref{eq:distflow-soc} is represented by a
rotated second-order cone and relaxes the AC current equality.  Published
exactness conditions \cite{gan2015radialOPF} do not directly cover the present
objective and synchronization constraints.  The numerical study therefore
reports the conic gap and an independently recovered AC power-flow residual.

%% file: sections/pll_model.tex
\subsection{Reduced PI-PLL Model}
\label{sec:pll_model}

At the $n$ GFL airport ports, let $D=\diag(V_1,\ldots,V_n)$ and let
$Z_{\rm red}=R+\mathrm{j}X$ be the series-only reduced bus impedance on the
per-unit base of Subsection~\ref{sec:network_model}.  Let $\mathcal P_i$ denote the path from the root
to port $i$. For a series tree, a current at $j$ affects the voltage
at $i$ through their shared branches, giving
\begin{equation}
 (Z_{\rm red})_{ij}=\sum_{e\in\mathcal P_i\cap\mathcal P_j}
 (r_e+\mathrm{j}x_e).
\end{equation}
At one scheduled operating point, suppress the time index and define $\delta_{ij}=\theta_i-\theta_j$ and
\begin{align}
H_{ij}={}&(R_{ij}p_j+X_{ij}q_j)\cos\delta_{ij}\nonumber\\
&+(R_{ij}q_j-X_{ij}p_j)\sin\delta_{ij},                 \label{eq:h-matrix}\\
K={}&D-HD^{-1}.                                         \label{eq:stiffness}
\end{align}
We take $K$ as the stiffness matrix of the reduced model. In particular,
the diagonal is $V_i-(R_{ii}p_i+X_{ii}q_i)/V_i$. For positive $X_{ii}$,
reactive injection reduces $q_i$ and increases this diagonal at fixed
voltage. The off-diagonal terms couple that response to the other ports.
For angle deviations $x$ and integrator states $z$, the homogeneous
PI-PLL dynamics are
\begin{equation}
\dot x=-k_pKx+k_i z,\qquad \dot z=-Kx,\qquad k_p,k_i>0. \label{eq:pi-pll}
\end{equation}
The operator $\He(A):=(A+A^\top)/2$ denotes the symmetric part.  The gains are common to all ports in the same normalization as $K$.
The operating point is held fixed for this small-signal analysis. The
model omits inner converter loops, current limits in the control dynamics,
and protection switching.

%% file: sections/main_method.tex
\section{Synchronization-Constrained Clearing}
\label{sec:method}

\input{sections/certificate}
\input{sections/market_and_decomposition}

%% file: sections/certificate.tex
\subsection{From Stiffness to PLL Stability}
\label{sec:certificate}

\begin{proposition}[PI-PLL bridge]
\label{prop:pi-pll-bridge}
Let $\kappa=k_i/k_p^2$.  If a symmetric $P\succ0$ satisfies
$\He\{P(K-\kappa I)\}\succ0$, then \eqref{eq:pi-pll} is Hurwitz.
\end{proposition}

\begin{IEEEproof}
Evaluating the inequality on each right eigenvector gives
$\Re\lambda>\kappa$ for every eigenvalue $\lambda$ of $K$.
Eliminating $z$ from the eigenvalue equations for \eqref{eq:pi-pll}
gives $[s^2I+(k_ps+k_i)K]x=0$, with $x\ne0$.
For $\Re s\ge0$, $k_ps+k_i$ has positive real part. Hence an
eigenvalue of $K$ would satisfy
\begin{equation*}
\lambda=-\frac{s^2}{k_ps+k_i}
=\kappa-\frac{s}{k_p}-\frac{k_i^2}{k_p^2(k_ps+k_i)}.
\end{equation*}
The last term has strictly negative real part, so
$\Re\lambda<\kappa$, a contradiction.
\end{IEEEproof}

Fix $E=\diag(\eta_1,\ldots,\eta_n)\succ0$ offline and select a stiffness
reserve $\mu>0$.  We use $P=E^2D^{-1}$ and impose the scale-invariant condition
\begin{equation}
\He\{P(K-\kappa I)\}\succeq\mu P.                       \label{eq:reserve}
\end{equation}
Thus scaling all $\eta_i$ by the same positive number has no effect.  The
reserve $\mu$ is a stiffness offset, distinct from a damping ratio or
spectral-abscissa margin.  With $S=DE^{-1}$, congruence transforms
\eqref{eq:reserve} exactly into
\begin{equation}
M=D^2-(\kappa+\mu)D-\He(EHE^{-1})\succeq0.              \label{eq:transformed}
\end{equation}

\subsection{Continuous-Angle SOCP Certificate}
\label{sec:soc_certificate}

Because the branch-flow variable is $v_i=V_i^2$, the exact diagonal of
\eqref{eq:transformed} is
\begin{equation}
m_{ii}=v_i-(\kappa+\mu)\sqrt{v_i}-R_{ii}p_i-X_{ii}q_i. \label{eq:exact-diagonal}
\end{equation}
For a fixed $V_i^{\rm r}>0$, concavity of the square root gives the affine
lower bound
\begin{align}
\underline m_i={}&v_i-\frac{\kappa+\mu}{2V_i^{\rm r}}
\left[v_i+(V_i^{\rm r})^2\right]\nonumber\\
&-R_{ii}p_i-X_{ii}q_i\le m_{ii},                       \label{eq:tangent-diagonal}\\
m_{ii}-\underline m_i={}&
\frac{\kappa+\mu}{2V_i^{\rm r}}
\left(\sqrt{v_i}-V_i^{\rm r}\right)^2.                 \label{eq:tangent-gap}
\end{align}
Equation~\eqref{eq:tangent-gap} quantifies the conservatism introduced by the
squared-voltage tangent.

For $i<j$, set $\rho_{ij}=\eta_i/\eta_j$ and write $M_{ij}=-g_{ij}(\delta_{ij})$ with
$g_{ij}(\delta)=c_{ij}\cos\delta+s_{ij}\sin\delta$, where
\begin{align}
c_{ij}={}&\tfrac12\{\rho_{ij}(R_{ij}p_j+X_{ij}q_j)
+\rho_{ij}^{-1}(R_{ji}p_i+X_{ji}q_i)\},\\
s_{ij}={}&\tfrac12\{\rho_{ij}(R_{ij}q_j-X_{ij}p_j)
-\rho_{ij}^{-1}(R_{ji}q_i-X_{ji}p_i)\}.                \label{eq:pair-coefficients}
\end{align}
Let $\delta_{ij}\in[\underline\delta_{ij},\overline\delta_{ij}]$, with center
$\bar\delta_{ij}$ and half-width $0<\gamma_{ij}\le\pi$, and rotate
\begin{equation}
\widehat h_{ij}:=
\begin{bmatrix}\widehat c_{ij}\\\widehat s_{ij}\end{bmatrix}
=
\begin{bmatrix}\cos\bar\delta_{ij}&\sin\bar\delta_{ij}\\
-\sin\bar\delta_{ij}&\cos\bar\delta_{ij}\end{bmatrix}
\begin{bmatrix}c_{ij}\\s_{ij}\end{bmatrix}.
\end{equation}
Let $e_1=(1,0)^\top$. After rotation, the convex hull of the unit
arc is $\{w:\|w\|_2\le1,\ e_1^\top w\ge\cos\gamma_{ij}\}$.
For each sign $\sigma=\pm1$, maximizing
$\sigma\widehat h_{ij}^{\top}w$ over this set gives the same
support as the arc. Dualizing the chord inequality leaves a maximum
over the unit disk, equal to the Euclidean norm of the shifted
coefficient. Strict feasibility holds for $\gamma_{ij}>0$. Thus
$u_{ij}\ge\max_{\delta}|g_{ij}(\delta)|$ on the interval is
equivalent to the existence of multipliers satisfying

\begin{align}
\left\|\sigma\widehat h_{ij}+\lambda^\sigma_{ij}e_1\right\|_2
&\le u_{ij}+\lambda^\sigma_{ij}\cos\gamma_{ij},\label{eq:arc-dual}\\
\lambda^\sigma_{ij}&\ge0,\qquad \sigma\in\{-1,1\}.\nonumber
\end{align}
For a singleton interval ($\gamma_{ij}=0$), use the two linear
bounds $u_{ij}\ge\pm\widehat c_{ij}$ directly.

Allocate nonnegative $a_{ij}$ and $b_{ij}$ to ports $i$ and $j$.
Each pair uses part of the diagonal available at its endpoints.
\begin{subequations}\label{eq:sdd}
\begin{align}
\left\|\begin{bmatrix}2u_{ij}\\a_{ij}-b_{ij}\end{bmatrix}\right\|_2
&\le a_{ij}+b_{ij},\\
\sum_{j>i}a_{ij}+\sum_{j<i}b_{ji}&\le\underline m_i.
\end{align}
\end{subequations}
These are factor-width-two, or scaled-diagonally-dominant, matrix-cone
constraints \cite{boman2005factorWidth}.

\begin{theorem}[Robust all-pair certificate]
\label{thm:robust-certificate}
Suppose $V_i>0$, the gain and impedance normalizations are shared, $E$ and
$V^{\rm r}$ are fixed, and the operating angle differences lie in their
specified intervals.  If \eqref{eq:tangent-diagonal},
\eqref{eq:arc-dual}, and \eqref{eq:sdd} hold for every unordered pair, then
\eqref{eq:reserve} holds for every independently selected pair angle in those
intervals and therefore for every network-consistent nodal-angle vector in the
box.  Consequently, \eqref{eq:pi-pll} is Hurwitz.
\end{theorem}

\begin{IEEEproof}
For any admissible angles, \eqref{eq:arc-dual} and \eqref{eq:sdd}
give $M_{ij}^2\le u_{ij}^2\le a_{ij}b_{ij}$. The block with
diagonal $(a_{ij},b_{ij})$ and off-diagonal $M_{ij}$ is therefore
positive semidefinite. Embed each block at its two ports and sum.
This recovers every off-diagonal of $M$. The remaining diagonal
is nonnegative by \eqref{eq:sdd} and \eqref{eq:tangent-gap}.
Hence $M\succeq0$. Congruence recovers \eqref{eq:reserve}, and
Proposition~\ref{prop:pi-pll-bridge} completes the implication.
\end{IEEEproof}

For nondegenerate intervals the certificate uses three second-order
cones per pair and period. The arc bound is exact for each pair.
The voltage tangent and SDD decomposition restrict the schedules
that can be certified. Separately, the branch-flow relaxation can
admit points that require an AC feasibility check. The result applies
pointwise to the linearization at each scheduled operating point.
It gives no guarantee for switching between operating points.

Let $\mathcal Y_{\rm PLL}$ collect
\eqref{eq:tangent-diagonal}, \eqref{eq:arc-dual}, and \eqref{eq:sdd} over all
port pairs and time periods.

%% file: sections/market_and_decomposition.tex
\subsection{Integrated System-Cost Clearing Formulation}
\label{sec:clearing}

In this subsection, let $x\in\mathcal X_A$ collect the continuous fleet variables in
Subsection~\ref{sec:fleet_model}.  Let $y$ collect the branch-flow and
certificate variables, and define $\mathcal Y_G$ by the intersection of the
network set $\mathcal Y_{\rm net}$ and the synchronization set
$\mathcal Y_{\rm PLL}$, using network-side airport copies $(p^G,q^G)$.
Separate fleet copies $(p^A,q^A)$ make the physical coupling explicit.  The
centralized system-cost clearing problem is
\begin{subequations}\label{eq:clearing}
\begin{align}
 \min_{x,y}\quad & C_A(x)+C_G(y)\label{eq:clearing-obj}\\
 \mathrm{s.t.}\quad&x\in\mathcal X_A,\quad y\in\mathcal Y_G,\label{eq:clearing-local}\\
 &p^A-p^G=0,\qquad q^G-q^A=0.\label{eq:clearing-consensus}
\end{align}
\end{subequations}
Here $C_G$ contains the interval-weighted wholesale cost of the lossy root
injection.  The implemented $C_A$ contains flight-arc operating cost, a
nonnegative battery-throughput charge on $c+d$, and a convex reactive-service
cost proportional to $|q^A|$.  Thus \eqref{eq:clearing} is an SOCP for the
continuous cohort model.

\subsection{Consensus-Price Interpretation}
\label{sec:consensus_prices}

Let $\lambda^P$ and $\lambda^Q$ multiply the two equalities in the exact
orientations shown in \eqref{eq:clearing-consensus}.  The fleet-dependent part
of the Lagrangian is
\begin{equation}
 C_A(x)+\langle\lambda^P,p^A\rangle
          -\langle\lambda^Q,q^A\rangle.                  \label{eq:fleet-lagrangian}
\end{equation}
Consequently, a positive $\lambda^P_{at}$ is paid by a positive charging
load, whereas a positive $\lambda^Q_{at}$ remunerates a positive reactive
injection.  Because the equality variables are MW and MVAr while the objective
is an interval cost, the reported energy prices are
$\pi^P_{at}=\lambda^P_{at}/\Delta_t$ in \$/MWh and
$\pi^Q_{at}=\lambda^Q_{at}/\Delta_t$ in \$/MVArh.  We call these quantities
stability-constrained consensus prices.

Assume a finite attained optimum, closed convex local sets, and a
feasible point in their relative interiors. Strong duality then
gives supporting prices for the continuous clearing problem.
For a perturbation $b$ on the right of \eqref{eq:clearing-consensus},
$-\lambda$ is a subgradient of optimal cost at $b=0$. We use this
sign in the sensitivity checks. Prices can be nonunique, and AC
recovery alone gives no price interpretation for the nonlinear model.

\subsection{Fixed Two-Block Distributed Solution}
\label{sec:admm}

Define $A x+B y=0$ by stacking the two signed
residuals in \eqref{eq:clearing-consensus}.  With a fixed penalty $\rho>0$ and
scaled dual $u$, standard two-block ADMM gives
\begin{subequations}\label{eq:admm}
\begin{align}
x^{k+1}&=\arg\min_{x\in\mathcal X_A} C_A(x)
 +\frac{\rho}{2}\|Ax+By^k+u^k\|_2^2,\label{eq:admm-x}\\
y^{k+1}&=\arg\min_{y\in\mathcal Y_G} C_G(y)
 +\frac{\rho}{2}\|Ax^{k+1}+By+u^k\|_2^2,\label{eq:admm-y}\\
u^{k+1}&=u^k+Ax^{k+1}+By^{k+1}.\label{eq:admm-u}
\end{align}
\end{subequations}
The fleet and grid blocks remain convex; grouping all network and certificate
variables in $y$ preserves the standard two-block structure.  Under the usual
saddle-point assumptions, the fixed iteration has the convergence guarantee
in \cite{boyd2011admm}.  At each step the operators exchange their airport power schedules.
Let $w_G^k$ stack the network copies of both powers. At the interface,
the two stopping tests use $\|Ax^k+By^k\|_2$ and
$\rho\|w_G^k-w_G^{k-1}\|_2$. The unscaled multipliers are $\rho u^k$.
We compare the terminal objective and prices with a centralized SOCP.

%% file: sections/case_studies.tex
\section{Case Studies}
\label{sec:case_studies}

\subsection{Test System and Validation Protocol}

We use the Baran--Wu feeder~\cite{baran1989distribution} from
\texttt{pandapower} 2.14.6 (\texttt{case33bw}) on its 10-MVA base.
Figure~\ref{fig:airport-network} shows the 32 active branches and
four synthetic airports. The grid connection is bus 1 in the figure
(index 0 in the model). North, West, East, and South correspond to
model indices 6, 17, 24, and 32. We use the public topology,
impedances, and base loads. The airport locations, flight data, controller
parameters, and uniform 0.40-kA branch limit are study assumptions.

The fleet starts with three aircraft and 0.72 MWh at each airport.
Charging and discharging efficiencies are both 0.95. Each ground arc
accommodates six aircraft and each flight arc two. Index missions
$m=0,\ldots,7$ from top to bottom in Fig.~\ref{fig:airport-network}.
For departure option $o=0$ (early) or $1$ (late), the flight cost per
aircraft is $20+0.5m+1.5o$ USD. The active and reactive base loads
share the interval multipliers $(0.55,0.65,0.75,0.85,0.90,0.85,0.75,0.65)$.
Wholesale prices are $(35,30,32,48,80,65,45,38)$ USD/MWh.
Table~\ref{tab:study-data} gives the remaining parameters.

\begin{table}[t]
\caption{Synthetic Airport Data and Operating Limits}
\label{tab:study-data}
\centering
\footnotesize
\setlength{\tabcolsep}{3pt}
\begin{tabular}{@{}l>{\raggedright\arraybackslash}p{0.62\columnwidth}@{}}
\toprule
\textbf{Item} & \textbf{Study value} \\
\midrule
Horizon and fleet & 8 half-hour intervals, 12 aircraft, 3 per airport initially and finally \\
Missions & 8 tasks of 2 aircraft; 16 eligible arcs; 0.065--0.080 MWh/flight \\
Battery and SOC & 0.30 MWh/aircraft; $[0.15,1.00]$; terminal minimum 0.75 \\
Per-aircraft interface & $P^c=0.25$ MW, $P^d=0.15$ MW,
$|Q|\le0.12$ MVAr \\
Station and feeder & $S=1.00$ MVA/airport; $V\in[0.90,1.10]$ p.u.;
$I\le0.40$ kA \\
Root exchange & Import $\le8$ MW; export prohibited \\
Default PI-PLL data & $k_p=1$, $k_i=0.91$, $\mu=0.04$,
$\eta_i=V_i^{\rm r}=1$, $|\delta_{ij}|\le0.12$ rad \\
Convex service costs & Battery throughput 8 USD/MWh; reactive support
1 USD/MVArh \\
\bottomrule
\end{tabular}
\end{table}

\begin{figure*}[t]
\centering
\includegraphics[width=\textwidth]{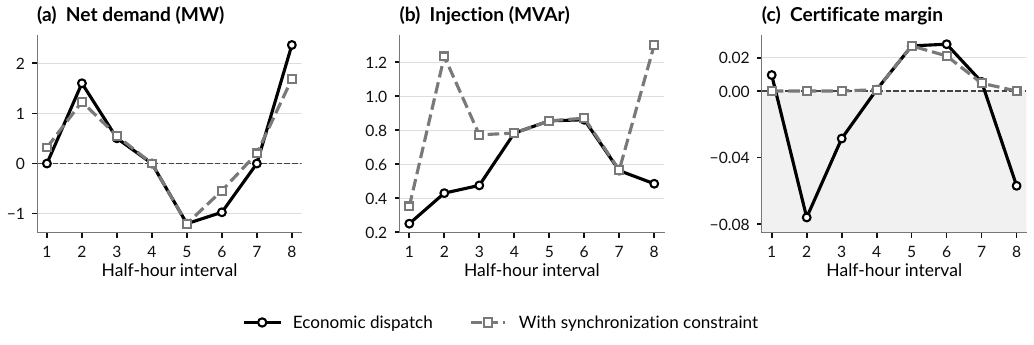}
\caption{Aggregate airport active demand, reactive injection, and minimum
affine-certificate eigenvalue.  Shading in (c) indicates violation of the sufficient condition. Both schedules meet the flight requirements.}
\label{fig:policy-trajectories}
\end{figure*}

\begin{figure*}[t]
\centering
\includegraphics[width=\textwidth]{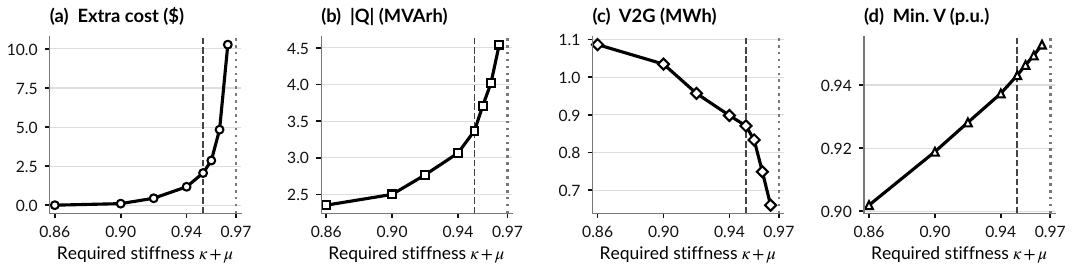}
\caption{Cost and flexibility response to the required stiffness.  Dashed lines mark the
default requirement of 0.95. Dotted lines mark 0.970, where the conic
problem is infeasible. Panel (d) shows the recovered AC voltage.}
\label{fig:stiffness-frontier}
\end{figure*}

We retain solutions with MOSEK status \emph{optimal} and report
infeasibility separately. The default stiffness requirement is
$\kappa+\mu=0.95$. As a numerical check, we evaluate the reduced
dynamics at zero angles and 256 additional angle vectors. We sample
each component uniformly on $[-0.06,0.06]$ rad and subtract the
vector mean (seed 20260828). This keeps every pairwise difference
within the specified interval. The theorem covers the continuous set.

For each period we form a symmetric comparison matrix with diagonal
$\underline m_i$ and off-diagonal $-\max_\delta|g_{ij}(\delta)|$.
Table~\ref{tab:policy} reports the smallest eigenvalue across periods
as $\lambda_{\min}^{\rm aff}$. The exact-diagonal check replaces
$\underline m_i$ by $m_{ii}$ while retaining the same off-diagonal
bounds. A positive semidefinite comparison matrix suffices since its
quadratic form at $|y|$ lower-bounds $y^\top M y$ for any $y$.

With four ports and eight periods, the certificate contributes
$3\binom{4}{2}\times8=144$ second-order cones, comprising two exact arc-support dual cones
and one factor-width-two cone per pair and period.  The radial relaxation adds
$32\times8=256$ branch cones and the station capability adds 32 cones.  Thus
the certificate scales as $O(n^2|\mathcal T|)$ because every reduced-impedance
pair is retained.  The number of cone constraints alone does not determine solve time.

\begin{table}[t]
\caption{System Cost and Flexibility by Operating Policy}
\label{tab:policy}
\centering
\footnotesize
\setlength{\tabcolsep}{2.5pt}
\begin{tabular*}{\columnwidth}{@{\extracolsep{\fill}}lrrrr@{}}
\toprule
Policy & Cost & $E^{\rm V2G}$ & $E^{|Q|}$ & $\lambda_{\min}^{\rm aff}$\\
 & (\$) & (MWh) & (MVArh) &  \\
\midrule
Economic & 930.876 & 1.086 & 2.352 & $-7.59{\times}10^{-2}$\\
PLL, full flexibility & 932.934 & 0.871 & 3.369 & $-4.29{\times}10^{-9}$\\
PLL, no V2G & 948.444 & 0 & 2.898 & $-1.59{\times}10^{-8}$\\
PLL, no $Q$ & \multicolumn{4}{c}{infeasible}\\
PLL, no V2G or $Q$ & \multicolumn{4}{c}{infeasible}\\
\bottomrule
\end{tabular*}
\par\smallskip
\parbox{0.98\columnwidth}{\footnotesize Negative certificate residuals of order
$10^{-8}$ are within the conic solve tolerance.  Cost is total system cost;
$E^{|Q|}=\sum_{a,t}\Delta_t|q^A_{at}|$.}
\end{table}

\begin{figure*}[t]
\centering
\includegraphics[width=\textwidth]{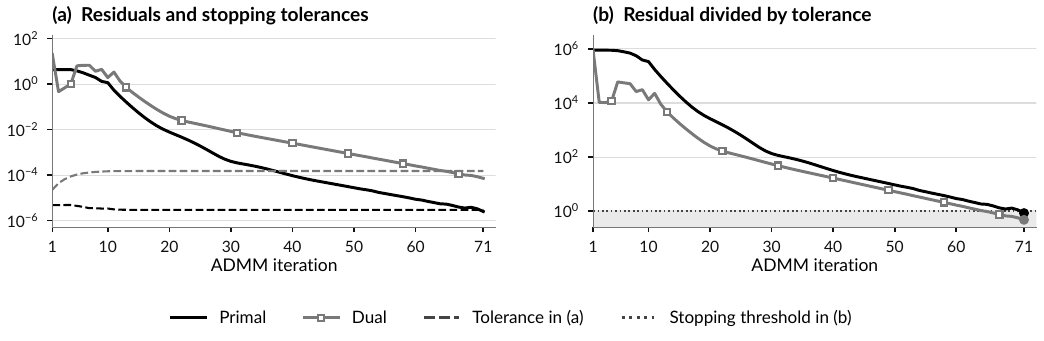}
\caption{Fixed two-block ADMM residuals and stopping-tolerance ratios.  Both
stopping tests are met at the reported termination, iteration 71.}
\label{fig:admm}
\end{figure*}

\subsection{Cost, Flexibility, and Stiffness Frontier}

The economic schedule without the certificate has a minimum affine-certificate
eigenvalue of $-0.0759$ and violates the sufficient certificate at the
default requirement.  Its worst sampled spectral abscissa is still $-0.4355$.
The failed certificate leaves stability over the full angle set
unresolved.  Enforcing the certificate raises
cost by \$2.058 (0.221\%), increases the time integral of absolute reactive power from 2.352 to
3.369 MVArh, and changes the charging/V2G
trajectory as shown in Fig.~\ref{fig:policy-trajectories}.  In the second interval, when wholesale energy is cheapest,
reactive injection rises from 0.430 to 1.235 MVAr.

Table~\ref{tab:interval} shows where the extra support comes from.
West and South each have five aircraft on the ground in interval~2.
Their combined net demand falls from 1.102 to 0.733 MW, accounting
for the fleet's reduction in this interval. Their combined reactive
injection increases from 0.430 to 1.155 MVAr. At South the schedule
uses the full reactive capability of five aircraft
($5\times0.12=0.60$ MVAr). At East the fleet continues to charge
at 0.25 MW with no reactive injection. The aggregate change thus
reflects how the optimizer uses the fleet at specific locations.

\begin{table}[t]
\centering
\caption{Airport Dispatch in the Lowest-Price Interval}
\label{tab:interval}
\footnotesize
\setlength{\tabcolsep}{3pt}
\begin{tabular*}{\columnwidth}{@{\extracolsep{\fill}}lrrrrr@{}}
\toprule
& Ground & \multicolumn{2}{c}{Net demand (MW)}
& \multicolumn{2}{c}{Injection (MVAr)}\\
\cmidrule(lr){3-4}\cmidrule(l){5-6}
Airport & fleet & Econ. & PLL & Econ. & PLL \\
\midrule
North & 1 & 0.250 & 0.250 & 0.000 & 0.080\\
West  & 5 & 0.466 & 0.366 & 0.104 & 0.555\\
East  & 1 & 0.250 & 0.250 & 0.000 & 0.000\\
South & 5 & 0.636 & 0.368 & 0.326 & 0.600\\
\midrule
Total & 12 & 1.601 & 1.233 & 0.430 & 1.235\\
\bottomrule
\end{tabular*}
\par\smallskip
\parbox{\columnwidth}{\footnotesize Econ.\ and PLL denote the economic
and synchronization-constrained schedules. Ground counts coincide.
Totals use unrounded values.}
\end{table}

The constrained schedule has a worst sampled spectral abscissa of $-0.475629$ for the adopted
reduced PI-PLL model.  Its maximum squared-voltage tangent gap is
$1.474\times10^{-3}$, while the exact-diagonal robust comparison retains a
minimum eigenvalue of $8.264\times10^{-4}$ when the affine inner certificate
is active to numerical tolerance.  Removing V2G raises cost by a
further \$15.510
(1.663\%), while removing reactive support makes the default-stiffness SOCP
infeasible, even when V2G remains available.  

Figure~\ref{fig:stiffness-frontier} shows the effect of increasing the required stiffness by varying
$k_i$ at fixed $k_p=1$ and $\mu=0.04$. Fleet and network limits
remain fixed.  Across the eight feasible points from
0.86 to 0.965, cost is nondecreasing: relative to the economic baseline, it
rises from essentially zero to \$10.276 (1.104\%).  Absolute reactive energy
rises from 2.352 to 4.545 MVArh, discharged
energy falls from 1.086 to \SI{0.660}{\mega\watt\hour}, and the minimum
recovered AC voltage rises from 0.901925 to 0.952779 p.u.  The point 0.970 is
infeasible under the selected fleet, station, voltage, and current limits.
For this parameter set, 0.965 is the largest feasible value in the sampled
sweep.

\subsection{AC Recovery and Angle Containment}

For all three feasible policies, the maximum branch-flow SOC gap is
$2.622\times10^{-9}$ p.u.$^2$.  Fixed-injection Newton--Raphson AC recovery
converges in every period and satisfies the static voltage and current limits.
Across these policies, the largest SOCP--AC voltage-magnitude mismatch is
$2.184\times10^{-9}$ p.u.; the largest root active- and reactive-power
mismatches are $1.193\times10^{-7}$ MW and
$7.548\times10^{-6}$ MVAr.  The maximum recovered airport-pair angle
difference is 0.0763435 rad, with zero violation of the specified
$[-0.12,0.12]$-rad interval.  The recovered steady-state points therefore lie
in the certificate's prescribed angle set.  Re-evaluating the exact
continuous-angle comparison matrix at the recovered AC voltage magnitudes
gives a minimum eigenvalue of $8.264\times10^{-4}$ across the two
certificate-enforced policies.  These results establish consistency between
the tight SOCP solutions and recovered steady-state operating points within
the reduced model.  

\subsection{Consensus Prices and Convergence}

In interval~2 the wholesale price is 30~\$/MWh. Under the
synchronization constraint the active consensus price ranges from
31.79~\$/MWh at East to 38.97~\$/MWh at West. South has the highest
reactive price, 2.59~\$/MVArh, where all available aircraft are
already providing their maximum reactive injection. At West the
reactive price is 1.00~\$/MVArh, equal to the modeled cost of providing
the service, and 0.045~MVAr of capability remains unused. These prices
reflect all active clearing constraints. Their differences cannot be
attributed solely to PLL synchronization.

Four selected active/reactive consensus multipliers were checked against
centered value-function perturbations of size $10^{-4}$.  The maximum absolute
and relative derivative errors are $1.509\times10^{-5}$ and
$7.745\times10^{-7}$, respectively.  A separate CLARABEL solve agrees with
the MOSEK primal objective to $4.131\times10^{-9}$ relative error.  The
multipliers are interpreted as consensus prices for the continuous convex
clearing problem.  The perturbation and solver comparisons confirm their sign,
units, and local numerical consistency.  Dual uniqueness and nonlinear-AC
locational pricing require additional analysis.

Finally, fixed two-block ADMM with $\rho=5$, absolute tolerance $10^{-7}$,
and relative tolerance $10^{-6}$ terminates in 71 iterations
(Fig.~\ref{fig:admm}).  Its primal residual is
$2.518\times10^{-6}$ against a $2.970\times10^{-6}$ tolerance, and its dual
residual is $7.211\times10^{-5}$ against a $1.511\times10^{-4}$ tolerance.
The terminal objective differs from the centralized SOCP by
$9.030\times10^{-6}$, or $9.679\times10^{-9}$ relative; maximum active and
reactive consensus-price differences are respectively
$6.232\times10^{-5}$ \$/MWh and $1.311\times10^{-4}$ \$/MVArh.  Every fleet
and network subproblem reaches MOSEK's \emph{optimal} status, and the terminal
injections satisfy static AC recovery and the prescribed angle limits (maximum
pair difference 0.0763439 rad, zero violation); the recovered-voltage exact-
certificate minimum is $8.2639\times10^{-4}$.  The sequential ADMM run took \SI{3.89}{\second} and its
centralized reference took \SI{1.04}{\second}.
In this four-airport study, decomposition reproduced the centralized
schedule cost at a higher runtime.

%% file: sections/conclusion.tex
\section{Conclusion}
\label{sec:conclusion}

Flight decisions determine how much active and reactive power an
aircraft fleet can exchange at each airport. Incorporating those
limits into a radial clearing model allows the scheduler to reserve
synchronization stiffness where the fleet connects. In the four-airport
case, the stability condition increased cost by 0.22\%. Disabling
discharge raised cost further, while removing reactive support made
the conic problem infeasible at the selected requirement. These two
services therefore had different operational roles.

The certificate covers the homogeneous reduced PI-PLL model at fixed
scheduled voltage magnitudes over continuous intervals of angle
differences. Independent AC recovery established steady-state consistency
in the feasible cases. Extending these results to individual aircraft
assignments, heterogeneous controllers, and converter dynamics with
current limiting requires additional models and validation.

%% file: references.bib
@article{bacic2026graphStability,
  author        = {Ba{\v{c}}i{\'c}, Iva and Niehues, Jakob and B{\"o}ttcher, Philipp C. and Dieball, Cai and Rydin Gorj{\~a}o, Leonardo and Benigni, Andrea and Hellmann, Frank and Witthaut, Dirk},
  title         = {A Graph Theoretic View on Small Signal Stability of Inverter-Based Power Grids},
  journal       = {arXiv preprint arXiv:2607.08260},
  year          = {2026},
  eprint        = {2607.08260},
  archiveprefix = {arXiv},
  doi           = {10.48550/arXiv.2607.08260},
  url           = {https://arxiv.org/abs/2607.08260}
}

@article{baran1989distribution,
  author = {Baran, M. E. and Wu, F. F.},
  title = {Network reconfiguration in distribution systems for loss reduction and load balancing},
  journal = {IEEE Transactions on Power Delivery},
  volume = {4},
  number = {2},
  pages = {1401--1407},
  year = {1989},
  doi = {10.1109/61.25627}
}

@article{boman2005factorWidth,
  author  = {Boman, Erik G. and Chen, Doron and Parekh, Ojas and Toledo, Sivan},
  title   = {On Factor Width and Symmetric {H}-Matrices},
  journal = {Linear Algebra and its Applications},
  year    = {2005},
  volume  = {405},
  pages   = {239--248},
  doi     = {10.1016/j.laa.2005.03.029}
}

@article{boyd2011admm,
  author  = {Boyd, Stephen and Parikh, Neal and Chu, Eric and Peleato, Borja and Eckstein, Jonathan},
  title   = {Distributed Optimization and Statistical Learning via the Alternating Direction Method of Multipliers},
  journal = {Foundations and Trends in Machine Learning},
  year    = {2011},
  volume  = {3},
  number  = {1},
  pages   = {1--122},
  doi     = {10.1561/2200000016}
}

@misc{chu2023stabilityPartI,
  author        = {Chu, Zhongda and Teng, Fei},
  title         = {Stability Constrained Optimization in High {IBR}-Penetrated Power Systems---Part {I}: Constraint Development and Unification},
  year          = {2023},
  eprint        = {2307.12151},
  archiveprefix = {arXiv},
  primaryclass  = {eess.SY},
  doi           = {10.48550/arXiv.2307.12151},
  url           = {https://arxiv.org/abs/2307.12151},
  note          = {Version 3, revised May 23, 2026}
}

@misc{chu2023stabilityPartII,
  author        = {Chu, Zhongda and Teng, Fei},
  title         = {Stability Constrained Optimization in High {IBR}-Penetrated Power Systems---Part {II}: Constraint Validation and Applications},
  year          = {2023},
  eprint        = {2307.12156},
  archiveprefix = {arXiv},
  primaryclass  = {eess.SY},
  doi           = {10.48550/arXiv.2307.12156},
  url           = {https://arxiv.org/abs/2307.12156},
  note          = {Version 3, revised May 23, 2026}
}

@article{chu2024sccPricing,
  author  = {Chu, Zhongda and Wu, Jingyi and Teng, Fei},
  title   = {Pricing of Short Circuit Current in High {IBR}-Penetrated System},
  journal = {Electric Power Systems Research},
  year    = {2024},
  volume  = {235},
  pages   = {110690},
  doi     = {10.1016/j.epsr.2024.110690}
}

@article{chu2025droStability,
  author  = {Chu, Zhongda and Teng, Fei},
  title   = {Managing the Uncertainty in System Dynamics Through Distributionally Robust Stability-Constrained Optimization},
  journal = {IEEE Transactions on Power Systems},
  year    = {2025},
  volume  = {40},
  number  = {1},
  pages   = {449--462},
  doi     = {10.1109/TPWRS.2024.3413974}
}

@article{chu2026unifiedMultistability,
  author  = {Chu, Zhongda and Teng, Fei},
  title   = {A Unified Framework for Multi-Stability Constrained Optimization in {IBR}-Dominated Power Systems},
  journal = {IEEE Transactions on Sustainable Energy},
  year    = {2026},
  pages   = {1--14},
  note    = {Early Access},
  doi     = {10.1109/TSTE.2026.3692222}
}

@article{chung2004rescheduling,
  author  = {Chung, C. Y. and Wang, L. and Howell, F. and Kundur, P.},
  title   = {Generation Rescheduling Methods to Improve Power Transfer Capability Constrained by Small-Signal Stability},
  journal = {IEEE Transactions on Power Systems},
  year    = {2004},
  volume  = {19},
  number  = {1},
  pages   = {524--530},
  doi     = {10.1109/TPWRS.2003.820700}
}

@article{condren2006expectedSecurity,
  author  = {Condren, J. and Gedra, T. W.},
  title   = {Expected-Security-Cost Optimal Power Flow With Small-Signal Stability Constraints},
  journal = {IEEE Transactions on Power Systems},
  year    = {2006},
  volume  = {21},
  number  = {4},
  pages   = {1736--1743},
  doi     = {10.1109/TPWRS.2006.882453}
}

@article{dong2026flightAware,
  author  = {Dong, Hanjiang and Chung, Chi-yung and Chen, Yixi and Zhu, Jizhong and Cui, Ziyu and Fu, Xiaowen and Yang, Haosen},
  title   = {Evaluating Flight-Aware Charging for Electric Aircraft Under Airport-Specific~Pricing},
  journal = {Transport Policy},
  year    = {2026},
  volume  = {186},
  pages   = {104229},
  doi     = {10.1016/j.tranpol.2026.104229}
}

@article{du2020dcEVstability,
  author  = {Du, Wenjuan and Fu, Qiang and Wang, H. F.},
  title   = {Small-Signal Stability of a {DC} Network Planned for Electric Vehicle Charging},
  journal = {IEEE Transactions on Smart Grid},
  year    = {2020},
  volume  = {11},
  number  = {5},
  pages   = {3748--3762},
  doi     = {10.1109/TSG.2020.2982431}
}

@article{fu2020dcEVplanning,
  author  = {Fu, Qiang and Du, Wenjuan and Wang, H. F.},
  title   = {Planning of the {DC} System Considering Restrictions on the Small-Signal Stability of {EV} Charging Stations and Comparison Between Series and Parallel Connections},
  journal = {IEEE Transactions on Vehicular Technology},
  year    = {2020},
  volume  = {69},
  number  = {10},
  pages   = {10724--10735},
  doi     = {10.1109/TVT.2020.3006480}
}

@article{gan2000sssopf,
  author  = {Gan, Deqiang and Thomas, Robert J. and Zimmerman, Ray D.},
  title   = {Stability-Constrained Optimal Power Flow},
  journal = {IEEE Transactions on Power Systems},
  year    = {2000},
  volume  = {15},
  number  = {2},
  pages   = {535--540},
  doi     = {10.1109/59.867137}
}

@article{gan2015radialOPF,
  author  = {Gan, Lingwen and Li, Na and Topcu, Ufuk and Low, Steven H.},
  title   = {Exact Convex Relaxation of Optimal Power Flow in Radial Networks},
  journal = {IEEE Transactions on Automatic Control},
  year    = {2015},
  volume  = {60},
  number  = {1},
  pages   = {72--87},
  doi     = {10.1109/TAC.2014.2332712}
}

@article{guo2022aviationToGrid,
  author  = {Guo, Zekun and Zhang, Jinning and Zhang, Rui and Zhang, Xin},
  title   = {Aviation-to-Grid Flexibility Through Electric Aircraft Charging},
  journal = {IEEE Transactions on Industrial Informatics},
  year    = {2022},
  volume  = {18},
  number  = {11},
  pages   = {8149--8159},
  doi     = {10.1109/TII.2021.3128252}
}

@article{jiang2026stabilityMarket,
  author  = {Jiang, Yihang and Zhao, Shuqiang and Wang, Chutong},
  title   = {A Stability-Constrained Market Clearing and Pricing Approach for Coordinated Frequency and Voltage Security in High-Renewable Electric Power Systems},
  journal = {Applied Energy},
  year    = {2026},
  volume  = {408},
  pages   = {127425},
  doi     = {10.1016/j.apenergy.2026.127425}
}

@article{kempton2005v2gfundamentals,
  author  = {Kempton, Willett and Tomi{\'c}, Jasna},
  title   = {Vehicle-to-Grid Power Fundamentals: Calculating Capacity and Net Revenue},
  journal = {Journal of Power Sources},
  year    = {2005},
  volume  = {144},
  number  = {1},
  pages   = {268--279},
  doi     = {10.1016/j.jpowsour.2004.12.025}
}

@article{li2014evDLMP,
  author  = {Li, Ruoyang and Wu, Qiuwei and Oren, Shmuel S.},
  title   = {Distribution Locational Marginal Pricing for Optimal Electric Vehicle Charging Management},
  journal = {IEEE Transactions on Power Systems},
  year    = {2014},
  volume  = {29},
  number  = {1},
  pages   = {203--211},
  doi     = {10.1109/TPWRS.2013.2278952}
}

@article{li2019sequentialSSS,
  author  = {Li, Yongjie and Geng, Guangchao and Jiang, Quanyuan and Li, Wenlei and Shi, Xuhua},
  title   = {A Sequential Approach for Small Signal Stability Enhancement With Optimizing Generation Cost},
  journal = {IEEE Transactions on Power Systems},
  year    = {2019},
  volume  = {34},
  number  = {6},
  pages   = {4828--4836},
  doi     = {10.1109/TPWRS.2019.2918171}
}

@article{li2026aircraftBss,
  author = {Li, B. and Zhang, X. and Zeng, R. and Zhang, J.},
  title = {Coordinated Optimal Charging Scheduling of Multiple Electric Aircraft Battery Swapping Stations Under Grid Security Constraints},
  journal = {IEEE Transactions on Smart Grid},
  year = {2026},
  doi = {10.1109/TSG.2026.3742633},
  url = {https://doi.org/10.1109/TSG.2026.3742633}
}

@article{liu2025airportV2GA2G,
  author  = {Liu, Xuecheng and Fan, Peixiao and Yang, Jun and Tahmeed, Ullah},
  title   = {A Flexible Frequency Control Strategy for Airport-Microgrid Through Vehicle-to-Grid and Aviation-to-Grid},
  journal = {Journal of Energy Storage},
  year    = {2025},
  volume  = {125},
  pages   = {116980},
  doi     = {10.1016/j.est.2025.116980}
}

@article{pareek2021convexSSSOPF,
  author  = {Pareek, Parikshit and Nguyen, Hung D.},
  title   = {A Convexification Approach for Small-Signal Stability Constrained Optimal Power Flow},
  journal = {IEEE Transactions on Control of Network Systems},
  year    = {2021},
  volume  = {8},
  number  = {4},
  pages   = {1930--1941},
  doi     = {10.1109/TCNS.2021.3090205}
}

@inproceedings{paudyal2024evtolGridImpact,
  author    = {Paudyal, Priti and Abraham, Sherin Ann and Wang, Jiyu and Padullaparti, Harsha V. and Solanki, Bharatkumar},
  title     = {Study of {eVTOL} Charging Impact on Airport Electrical Grids},
  booktitle = {2024 IEEE/PES Transmission and Distribution Conference and Exposition},
  year      = {2024},
  pages     = {1--5},
  doi       = {10.1109/TD47997.2024.10555999}
}

@article{pullaguram2022inverterSSSOPF,
  author  = {Pullaguram, Deepak and Madani, Ramtin and Altun, Tuncay and Davoudi, Ali},
  title   = {Small-Signal Stability-Constrained Optimal Power Flow for Inverter Dominant Autonomous Microgrids},
  journal = {IEEE Transactions on Industrial Electronics},
  year    = {2022},
  volume  = {69},
  number  = {7},
  pages   = {7318--7328},
  doi     = {10.1109/TIE.2021.3102454}
}

@inproceedings{shihab2020evtolDispatch,
  author    = {Shihab, Syed A. M. and Wei, Peng and Shi, Jie and Yu, Nanpeng},
  title     = {Optimal {eVTOL} Fleet Dispatch for Urban Air Mobility and Power Grid Services},
  booktitle = {AIAA AVIATION 2020 Forum},
  year      = {2020},
  publisher = {American Institute of Aeronautics and Astronautics},
  doi       = {10.2514/6.2020-2906}
}

@techreport{solanki2023vertiport,
  author = {Solanki, Bharatkumar and Sanders, Peyton and Miller, Eric and Paudyal, Priti and Rathod, Bhavesh and others},
  title = {{Federal Aviation Administration} Vertiport Electrical Infrastructure Study},
  institution = {National Renewable Energy Laboratory},
  address = {Golden, CO, USA},
  number = {NREL/TP-5R00-86245},
  year = {2023},
  url = {https://www.nrel.gov/docs/fy24osti/86245.pdf}
}

@article{wang2019reactiveEV,
  author  = {Wang, Jingyuan and Bharati, Guna R. and Paudyal, Sumit and Ceylan, O{\u{g}}uzhan and Bhattarai, Bishnu P. and Myers, Kurt S.},
  title   = {Coordinated Electric Vehicle Charging With Reactive Power Support to Distribution Grids},
  journal = {IEEE Transactions on Industrial Informatics},
  year    = {2019},
  volume  = {15},
  number  = {1},
  pages   = {54--63},
  doi     = {10.1109/TII.2018.2829710}
}

@article{wang2024weakGridEV,
  author  = {Wang, Lu and Xiao, Junjie and Bauer, Pavol and Qin, Zian},
  title   = {Analytic Design of an {EV} Charger Controller for Weak Grid Connection},
  journal = {IEEE Transactions on Industrial Electronics},
  year    = {2024},
  volume  = {71},
  number  = {12},
  pages   = {15268--15279},
  doi     = {10.1109/TIE.2024.3398671}
}

@article{wang2026decentralizedSSSOPF,
  author        = {Wang, Shigeng and Geng, Sijia},
  title         = {Decentralized Stability-Constrained Optimal Power Flow for Inverter-Based Power Systems},
  journal       = {arXiv preprint arXiv:2604.17603},
  year          = {2026},
  eprint        = {2604.17603},
  archiveprefix = {arXiv},
  doi           = {10.48550/arXiv.2604.17603},
  url           = {https://arxiv.org/abs/2604.17603}
}

@article{wei2018networkEquilibrium,
  author  = {Wei, Wei and Wu, Lei and Wang, Jianhui and Mei, Shengwei},
  title   = {Network Equilibrium of Coupled Transportation and Power Distribution Systems},
  journal = {IEEE Transactions on Smart Grid},
  year    = {2018},
  volume  = {9},
  number  = {6},
  pages   = {6764--6779},
  doi     = {10.1109/TSG.2017.2723016}
}

@article{wu2025uamSmartCharging,
  author  = {Wu, Jiaman and Cao, Shangqing and Hansen, Mark and Gonz{\'a}lez, Marta C.},
  title   = {Integrating Urban Air Mobility Into the Power Grid Through Smart Charging Solutions},
  journal = {Transportation Research Part C: Emerging Technologies},
  year    = {2025},
  volume  = {179},
  pages   = {105281},
  doi     = {10.1016/j.trc.2025.105281}
}

@inproceedings{xu2025sequentialStability,
  author    = {Xu, Wangkun and Chu, Zhongda and Capitanescu, Florin and Teng, Fei},
  title     = {On the Incorporation of Stability Constraints Into Sequential Operational Scheduling},
  booktitle = {2025 IEEE Power \& Energy Society General Meeting},
  year      = {2025},
  pages     = {1--5},
  doi       = {10.1109/PESGM52009.2025.11225374}
}

@article{yang2023robustDFIGSSSOPF,
  author  = {Yang, Ziqing and Lin, Shunjiang and Yang, Yuerong and Chen, Shiyuan and Liu, Mingbo},
  title   = {Small-Signal Stability Constrained Optimal Power Flow of Power System With {DFIGs} Considering Wind Power Uncertainty},
  journal = {International Journal of Electrical Power \& Energy Systems},
  year    = {2023},
  volume  = {154},
  pages   = {109467},
  doi     = {10.1016/j.ijepes.2023.109467}
}

@article{yao2026aamPlanning,
  author  = {Yao, Canqi and Cheng, Jianqiang and Pan, Kai},
  title   = {Data-Driven Planning for Grid-Connected Advanced Air Mobility Networks},
  journal = {IEEE Transactions on Smart Grid},
  year    = {2026},
  note    = {Early Access},
  doi     = {10.1109/TSG.2026.3705960}
}

@article{yuan2026evtolPowerSystems,
  author  = {Yuan, Yujie and Lai, Chun Sing and Chi, Hao Ran and Wang, Hao and Tsang, Kim Fung},
  title   = {Power Systems and {eVTOL} Optimization With Information Exchange for Green and Safe Urban Air Mobility},
  journal = {Sensors},
  year    = {2026},
  volume  = {26},
  number  = {3},
  pages   = {888},
  doi     = {10.3390/s26030888}
}
